\documentclass[11pt]{article}

\usepackage[preprint]{acl}
\usepackage{times}
\usepackage{latexsym}
\usepackage[T1]{fontenc}
\usepackage[utf8]{inputenc}
\usepackage{microtype}
\usepackage{inconsolata}
\usepackage{amsmath}
\usepackage{amssymb}
\usepackage{amsthm}
\usepackage{booktabs}
\usepackage{graphicx}
\usepackage{xcolor}
\usepackage{enumitem}
\usepackage{xspace}
\usepackage{tikz}
\usetikzlibrary{arrows.meta,calc,positioning}
\usepackage{algorithm}
\usepackage{algpseudocode}

\newtheorem{proposition}{Proposition}
\newtheorem{assumption}{Assumption}
\newcommand{\method}{\textup{\textsc{Tally}}\xspace}

\title{Which Evicted Tokens Should a Constant-Memory Model Keep? Heavy-Hitter
Guarantees for Streaming Attention}

\author{
Zhihao Peng$^{1}$,
Haotian Liu$^{1}$,
Xin Zhang$^{2}$,
Jingyi Zhang$^{3}$,
Minghao Xu$^{2}$\\
$^{1}$School of Computer Science and Technology, Shandong University of Technology\\
$^{2}$School of Information Science and Engineering, Chongqing Jiaotong University\\
$^{3}$School of Computer Science and Engineering, Anhui University of Technology
}

\begin{document}
\maketitle

\begin{abstract}
A streaming language model with attention sinks and a recent window runs in
constant memory but forgets every token that leaves the window.  A small memory of
evicted key--value states can keep some of them, but the usual policies average
conflicting facts and say nothing about which facts survive.  Our answer to the
title's question is a classical one: keep the heavy hitters.  \method treats each
evicted token as a weighted arrival of the fact its key identifies and maintains
the memory as a weighted Misra--Gries summary under forward decay.  Every fact
whose decayed weight exceeds a $1/(M+1)$ share of the total is guaranteed to be
held by $M$ slots, which gives each fact's retention horizon in closed form.  Slots
hold the latest real key--value pair of their fact, so updates replace old values,
reads refresh the facts they use, and memories of separate stream segments merge
with the same guarantee.  On 128K-token streams with Llama-3.1-8B-Instruct,
\method improves on SnapKV by 7.5 points on LongMemEval and 19.3 on updated facts
at 3\% lower throughput, and on a controlled stream every fact is held for at least
its guaranteed horizon.
\end{abstract}

\section{Introduction}
\label{sec:intro}

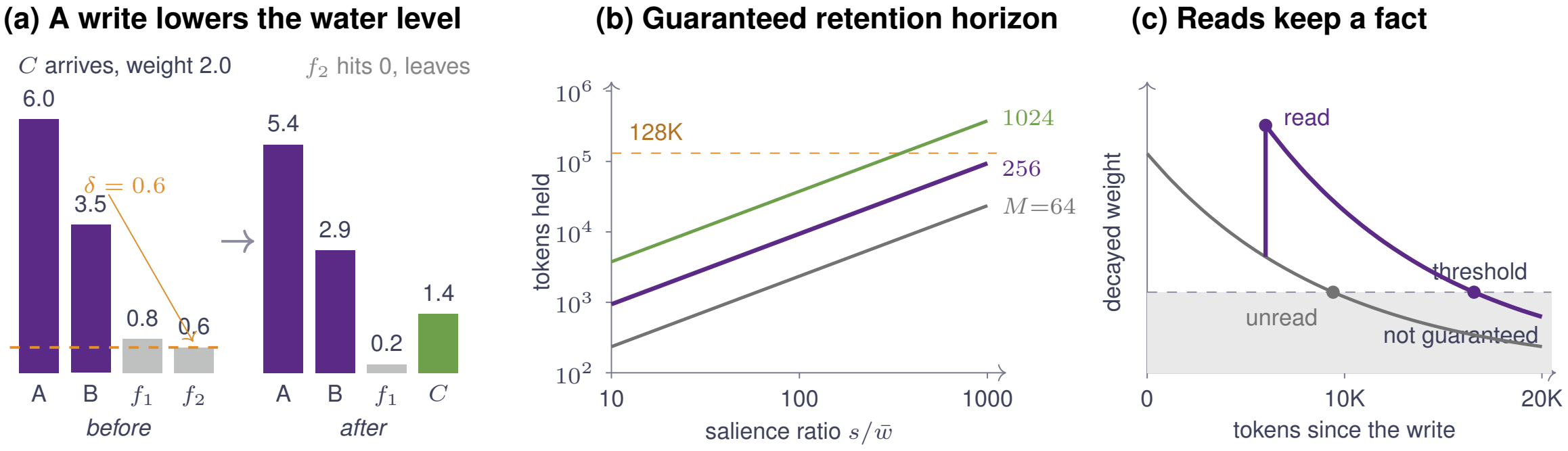
\begin{figure*}[t]
\centering
\resizebox{\textwidth}{!}{\definecolor{tPlum}{HTML}{5B2A86}
\definecolor{tAmber}{HTML}{E08E2B}
\definecolor{tSage}{HTML}{6E9F4A}
\definecolor{tInk}{HTML}{3D405B}
\definecolor{tGray}{HTML}{BFC0C0}
\begin{tikzpicture}[font=\sffamily\small,
  lab/.style={font=\sffamily\scriptsize, text=tInk},
  ttl/.style={font=\sffamily\bfseries\small, anchor=west}]
%% (a) water level
\node[ttl] at (-0.3,3.75) {(a) A write lowers the water level};
\def\bw{0.42}
% before
\node[lab, font=\sffamily\scriptsize\itshape] at (1.05,-0.58) {before};
\foreach \x/\h/\n/\c in {0/6.0/A/tPlum,0.55/3.5/B/tPlum,1.1/0.8/$f_1$/tGray,1.65/0.6/$f_2$/tGray}{
  \fill[\c] (\x,0) rectangle ++(\bw,\h*0.45);
  \node[lab, anchor=south] at (\x+0.21,\h*0.45) {\h};
  \node[lab, anchor=north] at (\x+0.21,0) {\n};
}
\draw[tAmber, thick, dashed] (-0.1,0.27) -- (2.2,0.27);
\node[lab, text=tAmber, anchor=west] at (0.55,2.0) {$\delta=0.6$};
\draw[tAmber, ->] (0.95,1.9) -- (1.85,0.33);
\node[lab, anchor=west] at (-0.15,3.25) {$C$ arrives, weight 2.0};
% after
\begin{scope}[xshift=2.6cm]
\node[lab, font=\sffamily\scriptsize\itshape] at (1.05,-0.58) {after};
\foreach \x/\h/\n/\c in {0/5.4/A/tPlum,0.55/2.9/B/tPlum,1.1/0.2/$f_1$/tGray,1.65/1.4/$C$/tSage}{
  \fill[\c] (\x,0) rectangle ++(\bw,\h*0.45);
  \node[lab, anchor=south] at (\x+0.21,\h*0.45) {\h};
  \node[lab, anchor=north] at (\x+0.21,0) {\n};
}
\node[lab, text=tGray!70!black, anchor=west] at (0.3,3.25) {$f_2$ hits 0, leaves};
\end{scope}
\draw[tInk!60, ->, thick] (2.15,1.4) -- (2.5,1.4);

%% (b) guaranteed horizon
\begin{scope}[xshift=6.3cm]
\node[ttl] at (-0.3,3.75) {(b) Guaranteed retention horizon};
\draw[tInk!70, ->] (0,0) -- (4.2,0);
\draw[tInk!70, ->] (0,0) -- (0,3.1);
\foreach \x/\t in {0/10,2/100,4/1000}{\draw[tInk!70] (\x,0) -- (\x,-0.06); \node[lab, anchor=north] at (\x,-0.05) {\t};}
\foreach \y/\t in {0/$10^2$,0.75/$10^3$,1.5/$10^4$,2.25/$10^5$,3/$10^6$}{\draw[tInk!70] (0,\y) -- (-0.06,\y); \node[lab, anchor=east] at (-0.05,\y) {\t};}
\node[lab, anchor=north] at (2.0,-0.38) {salience ratio $s/\bar w$};
\node[lab, rotate=90] at (-0.75,1.5) {tokens held};
\draw[tAmber, dashed] (0,2.338) -- (4.1,2.338);
\node[lab, text=tAmber!80!black, anchor=south west] at (0.05,2.34) {128K};
\draw[tGray!60!black, line width=1pt] (0,0.278) -- (4,1.779);
\draw[tPlum, line width=1.3pt] (0,0.730) -- (4,2.230);
\draw[tSage, line width=1pt] (0,1.182) -- (4,2.682);
\node[lab, anchor=west, text=tGray!60!black] at (4.02,1.779) {$M{=}64$};
\node[lab, anchor=west, text=tPlum] at (4.02,2.18) {$256$};
\node[lab, anchor=west, text=tSage] at (4.02,2.72) {$1024$};
\end{scope}

%% (c) a fact's counter over time
\begin{scope}[xshift=12.0cm]
\node[ttl] at (-0.3,3.75) {(c) Reads keep a fact};
\draw[tInk!70, ->] (0,0) -- (4.35,0);
\draw[tInk!70, ->] (0,0) -- (0,3.1);
\foreach \x/\t in {0/0,2.1/10K,4.2/20K}{\draw[tInk!70] (\x,0) -- (\x,-0.06); \node[lab, anchor=north] at (\x,-0.05) {\t};}
\node[lab, anchor=north] at (2.1,-0.38) {tokens since the write};
\node[lab, rotate=90] at (-0.35,1.5) {decayed weight};
\fill[tGray!35] (0,0) rectangle (4.3,0.858);
\draw[tInk!60, dashed] (0,0.858) -- (4.3,0.858);
\node[lab, anchor=south east] at (4.3,0.13) {not guaranteed};
\node[lab, anchor=south west] at (2.9,0.86) {threshold};
\draw[tGray!60!black, line width=1pt] plot[smooth] coordinates {(0.000,2.333) (0.210,2.098) (0.420,1.887) (0.630,1.697) (0.840,1.526) (1.050,1.372) (1.260,1.234) (1.470,1.110) (1.680,0.998) (1.890,0.897) (2.100,0.807) (2.310,0.726) (2.520,0.653) (2.730,0.587) (2.940,0.528) (3.150,0.475) (3.360,0.427) (3.570,0.384) (3.780,0.345) (3.990,0.310) (4.200,0.279)};
\draw[tPlum, line width=1.3pt] (1.26,1.234) -- (1.26,2.634);
\draw[tPlum, line width=1.3pt] plot[smooth] coordinates {(1.260,2.634) (1.470,2.369) (1.680,2.130) (1.890,1.915) (2.100,1.722) (2.310,1.549) (2.520,1.393) (2.730,1.253) (2.940,1.126) (3.150,1.013) (3.360,0.911) (3.570,0.819) (3.780,0.737) (3.990,0.662) (4.200,0.596)};
\fill[tPlum] (1.26,2.634) circle (2pt);
\node[lab, text=tPlum, anchor=west] at (1.32,2.72) {read};
\fill[tGray!60!black] (1.978,0.858) circle (2pt);
\fill[tPlum] (3.477,0.858) circle (2pt);
\node[lab, text=tGray!60!black, anchor=north east] at (1.95,0.82) {unread};
\end{scope}
\end{tikzpicture}}
\caption{\method on the toy examples of Appendix~\ref{app:example}.
\textbf{(a)}~A full memory of four slots holds facts $A$ and $B$ and fillers
$f_1$ and $f_2$.  A new fact $C$ of weight 2.0 lowers every counter by the
smallest one, $\delta=0.6$; $f_2$ reaches zero and leaves, $C$ enters with the
remaining 1.4, and $A$ and $B$ lose only $\delta$.  \textbf{(b)}~The guaranteed
retention horizon of an unread fact, $sM/(e\bar w)-1$ tokens, grows linearly
with the memory size $M$ and with the ratio of the fact's salience $s$ to the
average arrival weight $\bar w$.  \textbf{(c)}~With $M=256$ and $s/\bar w=100$, an
unread fact is guaranteed to be held for 9,418 tokens; a read at 6,000 tokens adds to its weight and extends the guarantee to 16,559.}
\label{fig:overview}
\end{figure*}

Long-running language models face a constant-memory constraint: a dialogue, an
agent, or a monitoring service processes an unbounded stream, while the
key--value cache must stay bounded.  StreamingLLM keeps a few initial tokens as
attention sinks next to a recent window, which keeps generation stable over
millions of tokens \citep{xiao2024streamingllm}, but a token that leaves the
window can no longer affect any output.  Keeping a small memory of evicted
states next to the window restores a path from old content to new outputs.
Which states to keep is then the central question, and the memory is small: a
few hundred slots per head for a stream of a million tokens.

Existing answers are heuristics.  Heavy-hitter and observation-window policies
keep tokens that have received the most attention \citep{zhang2023h2o,li2024snapkv},
merging policies fold evicted tokens into similar retained ones
\citep{wan2024d2o,wang2024kvmerger}, and recent compaction methods fit a few
synthetic key--value pairs to reproduce the attention of reference queries
\citep{zweiger2026fast}.  Merging and fitting average the tokens they combine, so
an updated fact blends with its outdated version, and none of these policies says
which facts a memory of $M$ slots will still hold after a given number of tokens.
For a deployment that must decide how large a memory to provision, that is the
quantity that matters.

We observe that the problem has a classical form.  If each evicted token is an
arrival of the fact that its key identifies, weighted by the attention it
received, then the memory should hold the facts of largest total weight, which is
the frequent-items problem of data streams.  Its deterministic algorithms come with
guarantees that no heuristic policy offers.  \method maintains the memory as a
weighted Misra--Gries summary \citep{misra1982finding,berinde2010space}: an arrival
that matches a held fact adds its weight to that fact's counter and replaces its
key--value pair; a new fact takes a free slot, or, if the memory is full, lowers all
counters by the smallest of them and enters with what remains
(Figure~\ref{fig:overview}a).  No two facts are ever averaged.  With forward decay
\citep{cormode2009forward}, old weight fades at a chosen rate, and reads add weight
to the facts they use.

The guarantee of the summary translates into a statement about memory: every fact
whose decayed weight exceeds a $1/(M+1)$ share of the total decayed weight is held.
For a fact that is written once and never read, this gives a retention horizon in
closed form, $sM/(e\bar w)-1$ tokens at the best decay rate, where $s/\bar w$ is
the fact's salience relative to an average arrival (Figure~\ref{fig:overview}b).  A
fact that is read is refreshed and held longer (Figure~\ref{fig:overview}c).  The
same summaries are mergeable \citep{agarwal2013mergeable}: memories built on
separate segments of a stream combine into one with the same guarantee, so a long
document can be read in parallel shards.

On 128K-token streams with Llama-3.1-8B-Instruct and a GPU state of 3.3\% of the full cache,
\method is the most accurate method with bounded state on LongMemEval, LoCoMo, RULER, and
updated bindings, with its largest gain, 19.3 points over SnapKV, on updates.  On a controlled
stream with known fact identities, every fact is held for its guaranteed horizon, and the median
fact for 3.1 to 3.4 times longer.

Our contributions are:
\begin{itemize}[leftmargin=*,nosep]
  \item \textbf{Memory as a heavy-hitter summary.}  A write rule for the memory of
  a streaming model that is a weighted Misra--Gries summary over facts, with update
  semantics and no averaging, at $O(Md)$ cost per eviction.
  \item \textbf{Retention guarantees.}  Every fact above a $1/(M+1)$ share of the
  decayed weight is held, which yields a closed-form retention horizon and an
  optimal decay rate for a target horizon, and reads that use a fact extend its
  guarantee.
  \item \textbf{Exact and bounded reads.}  Slots hold real key--value pairs, so the
  memory is read as exact attention over the tokens it keeps, with a capped share
  that bounds the deviation from sink-window streaming.
  \item \textbf{Parallel ingestion.}  Memories built on disjoint segments merge with
  the same guarantee, which extends constant-memory streaming from a single stream
  to sharded reading of long inputs.
\end{itemize}

\section{Preliminaries}
\label{sec:prelim}

\paragraph{Sink-window streaming with a memory.}
Per layer and key--value head, the model keeps $s_0$ sink states, the $W$ most recent
states, and a memory of $M$ slots.  For a query $q$, let $Z_W$ and $o_W$ be the
softmax normalizer and output over sinks and window, and $Z_L$ and $o_L$ those over the
memory.  A token that leaves the window is offered to the memory once, at eviction.

\paragraph{Salience.}
While a token is in the window, it accumulates its salience $\sigma$, the attention
mass it receives from later queries summed over the query heads of its key--value
group, as heavy-hitter policies do \citep{zhang2023h2o}.  The salience is known at
eviction without knowledge of future queries.

\paragraph{Facts.}
A fact is the item that a key identifies: repeated mentions of a binding, and updates
of it, produce keys that are close to each other, while unrelated tokens produce keys
that are not.  We make this precise with a matching threshold $\theta$.

\begin{assumption}[Separation]
\label{ass:sep}
The keys of the arrivals of one fact have pairwise cosine similarity at least
$\theta$, and keys of different facts have similarity below $\theta$.
\end{assumption}

\noindent
Under Assumption~\ref{ass:sep}, matching an arrival to the held slot of highest
similarity, and declaring a new fact when that similarity is below $\theta$, recovers
fact identity exactly.  Without it, the guarantees below hold for the facts as
defined by the matching rule.

\section{\method}
\label{sec:method}

\subsection{Weighted Misra--Gries Writes}
\label{sec:write}

Each slot $j$ holds a key $\kappa_j$, a value $\nu_j$, and a counter $c_j\ge0$.  When a
token with key $k$, value $v$, and salience $\sigma$ is evicted at time $\tau$, its
arrival weight is $w=\sigma\,g(\tau)$, where $g$ is the forward-decay function of
Section~\ref{sec:decay}.  \method finds the slot $j^\star$ of highest key similarity
and applies one of three cases.
\begin{enumerate}[leftmargin=*,nosep]
  \item \textbf{Same fact.} If $\cos(k,\kappa_{j^\star})\ge\theta$, then
  $c_{j^\star}\gets c_{j^\star}+w$ and $(\kappa_{j^\star},\nu_{j^\star})\gets(k,v)$: the
  slot now holds the latest key--value pair of its fact.
  \item \textbf{New fact, free slot.} Otherwise, if a slot is free, it becomes
  $(k,v,w)$.
  \item \textbf{New fact, full memory.} Otherwise, let $\delta=\min(w,\min_jc_j)$.
  Every counter and $w$ are lowered by $\delta$; slots whose counter reaches zero are
  freed; and if $w>0$ remains, the fact takes a freed slot with counter $w$.
\end{enumerate}
The third case is the weighted Misra--Gries step \citep{misra1982finding,berinde2010space}.
A low-weight filler lowers every counter by its small weight and usually does not
enter, while a salient fact displaces the weakest slots.  Lowering all counters is
implemented with a global offset and a min-heap, so a write costs $O(Md)$ for the
similarity search and $O(\log M)$ for the counters.

\subsection{Forward Decay and Read Refresh}
\label{sec:decay}

With $g(\tau)=\gamma^{-\tau}$ for a rate $\gamma\in(0,1]$, the counter of a fact at time
$t$, multiplied by $\gamma^t$, estimates its \emph{decayed weight}
$f_t(x)=\sum_{\tau}w_\tau(x)\gamma^{t-\tau}$, in which an arrival of age $\ell$ counts
$\gamma^\ell$ times its salience \citep{cormode2009forward}.  Forward decay needs no
per-step rescaling; counters are renormalized when $g$ grows large.  A read adds weight
too: when a query gives slot $j$ the attention weight $\lambda\pi_j$ in the read of
Section~\ref{sec:read}, the fact of slot $j$ receives an arrival of weight
$\alpha\lambda\pi_j\,g(t)$ for a refresh rate $\alpha$.  A fact that is used therefore
keeps its counter, and a fact that is never read decays.

\subsection{Capped Exact Read}
\label{sec:read}

Every slot holds a real key--value pair, so the memory is read as plain attention over
the held tokens, $Z_L=\sum_je^{q^\top\kappa_j/\sqrt d}$ and
$o_L=\sum_j\pi_j\nu_j$ with $\pi_j=e^{q^\top\kappa_j/\sqrt d}/Z_L$, without count
corrections.  With $\lambda^\star=Z_L/(Z_W+Z_L)$, the share the memory takes in a joint
softmax, the output is
\begin{equation}
  o=(1-\lambda)\,o_W+\lambda\,o_L,\qquad\lambda=\min(\lambda^\star,\omega),
  \label{eq:read}
\end{equation}
which equals joint attention over sinks, window, and memory when $\lambda^\star\le\omega$
and otherwise caps the memory's share, so that the sinks keep control of the
normalization.  Algorithm~\ref{alg:tally} summarizes one step.

\begin{algorithm}[t]
\caption{\method for one layer and key--value head.}
\label{alg:tally}
\small
\begin{algorithmic}[1]
\For{each consumed or generated token at time $t$}
  \State read sinks and window ($Z_W,o_W$) and memory ($Z_L,o_L$)
  \State $\lambda\gets\min(Z_L/(Z_W+Z_L),\omega)$;\ $o\gets(1-\lambda)o_W+\lambda o_L$
  \State refresh: $c_j\gets c_j+\alpha\lambda\pi_j\gamma^{-t}$ for every slot
  \If{a token $(k,v,\sigma)$ leaves the window}
    \State $w\gets\sigma\gamma^{-t}$;\ $j^\star\gets\arg\max_j\cos(k,\kappa_j)$
    \If{$\cos(k,\kappa_{j^\star})\ge\theta$} $c_{j^\star}\gets c_{j^\star}+w$;\ $(\kappa_{j^\star},\nu_{j^\star})\gets(k,v)$
    \ElsIf{a slot is free} fill it with $(k,v,w)$
    \Else\ $\delta\gets\min(w,\min_jc_j)$; lower all $c_j$ and $w$ by $\delta$;
      free zeros; insert $(k,v,w)$ if $w>0$
    \EndIf
  \EndIf
\EndFor
\end{algorithmic}
\end{algorithm}

\subsection{Merging Memories}
\label{sec:merge}

Two memories built with the same forward-decay reference on disjoint segments of a
stream merge as Misra--Gries summaries \citep{agarwal2013mergeable}: counters of the same
fact are added, keeping the key--value pair of the later arrival; if more than $M$ facts
remain, the $(M+1)$-th largest counter is subtracted from all of them and the nonpositive
ones are dropped.  This lets a long input be split into shards that are read in parallel,
each from the same sinks, and their memories merged before the query is processed.

\begin{table*}[t]
\centering
\small
\setlength{\tabcolsep}{5pt}
\begin{tabular}{lrrrrrr}
\toprule
Method & LongMemEval & LoCoMo F1 & RULER-128K & Update-128K & GPU KV share & tok/s \\
\midrule
Full attention & 63.4 & 43.1 & 84.8 & 87.0 & 100\% & -- \\
\midrule
StreamingLLM & 35.6 & 25.4 & 49.2 & 41.0 & 3.1\% & 39.8 \\
H2O & 49.1 & 33.8 & 68.7 & 57.4 & 3.3\% & 35.2 \\
SnapKV & 50.4 & 34.5 & 71.2 & 60.1 & 3.3\% & 35.8 \\
KVMerger & 51.7 & 35.4 & 73.0 & 52.6 & 3.3\% & 33.1 \\
DHSA + CPU offload & 55.8 & 37.2 & 77.4 & 73.1 & 3.3\%$^{*}$ & 21.7 \\
\method & 57.9 & 39.2 & 78.6 & 79.4 & 3.3\% & 34.6 \\
\bottomrule
\end{tabular}
\caption{Main results on Llama-3.1-8B-Instruct with 128K-token streams.  GPU KV share is
relative to the full cache.  $^{*}$DHSA keeps 3.3\% of the cache on the GPU plus about 0.3\% of routing index and sketch
metadata, and its CPU cache grows with
the stream; the total state of \method is bounded.}
\label{tab:main}
\end{table*}

\section{Analysis}
\label{sec:analysis}

Write $W_t=\sum_xf_t(x)$ for the total decayed weight of all arrivals up to time $t$ and
$\hat W_t$ for the sum of the decayed counters $\gamma^tc_j$.  Proofs are in
Appendix~\ref{app:proofs}.

\begin{proposition}[Retention]
\label{prop:retain}
Under Assumption~\ref{ass:sep}, for every fact $x$ and time $t$, the decayed counter
$\hat f_t(x)$ of $x$, zero if $x$ is not held, satisfies
\[
  \hat f_t(x)\le f_t(x)\le\hat f_t(x)+\frac{W_t-\hat W_t}{M+1}.
\]
Hence every fact with $f_t(x)>W_t/(M+1)$ is held at time $t$, with the key--value pair of
its latest arrival.
\end{proposition}

\noindent
The threshold is a share of the total weight, so a memory of $M$ slots can be provisioned
for the facts it must keep, and the bound holds for every stream, including adversarial
ones, as long as facts are separated.

\begin{proposition}[Retention horizon]
\label{prop:horizon}
Suppose that all other arrivals, including read refreshes, add weight at most $\bar w$
per token, and that a fact is written once with salience $s$ and never read.  With
$1-\gamma=\varepsilon$, the fact is held for at least
$(1-\varepsilon)\log\bigl(s\varepsilon M/\bar w\bigr)/\varepsilon$ tokens.  The choice
$\varepsilon=e\bar w/(sM)$ gives a horizon of at least
\[
  L^\star=\frac{s\,M}{e\,\bar w}-1
\]
tokens.  Without decay, $\gamma=1$, no positive horizon can be guaranteed for every
stream.
\end{proposition}

\noindent
The horizon is linear in the memory size and in the salience ratio.  With $M=256$, a
fact a hundred times more salient than an average arrival is guaranteed to be held for
about 9,400 tokens; holding it for 128K tokens takes a salience ratio of about 1,400 at
$M=256$ or 350 at $M=1{,}024$.  The guarantee is a sufficient condition: a fact below the
threshold is not necessarily dropped, and reads extend it.

\begin{proposition}[Read refresh]
\label{prop:refresh}
Under the conditions of Proposition~\ref{prop:horizon}, if the fact is read at age $\ell_1$
with refresh weight $r$, it is held at every age $\ell\ge\ell_1$ for which
$(s\gamma^{\ell_1}+r)\gamma^{\ell-\ell_1}>\bar w/((1-\gamma)M)$.
\end{proposition}

\begin{proposition}[Updates and exact reads]
\label{prop:update}
Each held slot holds the key--value pair of the latest arrival of its fact, and no slot
ever holds an average of two arrivals.  If a fact is updated at time $\tau'$ and held at
time $t$, the attention output at $t$ depends on the value written at $\tau'$ with Jacobian
$\lambda\pi_jI$ and does not depend on earlier values of the fact.
\end{proposition}

\begin{proposition}[Bounded deviation]
\label{prop:stab}
For every query, $\lVert o-o_W\rVert\le\omega\lVert o_L-o_W\rVert\le2\omega V_{\max}$,
where $V_{\max}$ bounds the norms of values.
\end{proposition}

\noindent
Slots hold real values, so $\lVert o_L\rVert\le V_{\max}$ without any argument about averages.
If the excess loss of the model is $K$-Lipschitz in the largest change of an attention
output, the memory raises it by at most $2K\omega V_{\max}$ over sink-window streaming.

\begin{proposition}[Merging]
\label{prop:merge}
If two memories with $M$ slots summarize disjoint segments with total decayed weights
$W^{(1)}$ and $W^{(2)}$ under a common forward-decay reference, their merge of
Section~\ref{sec:merge} satisfies Proposition~\ref{prop:retain} for the union, with
$W_t=W^{(1)}+W^{(2)}$.
\end{proposition}

\paragraph{Cost and memory.}
A write costs one similarity search against $M$ slot keys, which the eviction path
batches across heads, and $O(\log M)$ for the counters; a refresh adds $M$ scalar updates
per step, folded into the read kernel.  A slot stores $2d+1$ values, against $2d+2$ for a
slot with a count and a utility, so the memory occupies $M(2d+1)$ values per head.

\section{Experiments}
\label{sec:experiments}

\subsection{Setup}
\label{sec:setup}

\paragraph{Model and configuration.}
We use Llama-3.1-8B-Instruct \citep{grattafiori2024llama} with 4 sink tokens, a recent
window of $W=4{,}096$, and $M=256$ memory slots per key--value head.  \method matches
facts with $\theta=0.92$ and uses the decay rate $\gamma=0.9999$, the refresh rate
$\alpha=4$, and the cap $\omega=0.25$.  Streams have 128K tokens of context followed by 256
generated tokens, and results are averaged over three seeds.  All runs use one NVIDIA
A100-SXM4-80GB GPU with CUDA 12.4, PyTorch 2.5, FlashAttention 2.6, BF16, and batch size 1.

\paragraph{Benchmarks and metrics.}
We report accuracy on LongMemEval \citep{wu2025longmemeval}, token-level F1 on LoCoMo
\citep{maharana2024locomo}, RULER at 128K tokens \citep{hsieh2024ruler}, and Update-128K,
the accuracy of returning the latest value of a binding that is updated twice and queried at
the end of a 128K-token context; 40\% of its examples are recent-update controls, with the last
update at most 4,096 tokens before the query, and 60\% are delayed updates, with lags from 8K to
128K tokens.  \emph{GPU KV share} is the
key--value state kept on the GPU as a share of the full 128K-token cache, counting each slot
counter as half a token; for \method it is $(4+4{,}096+256.5)/131{,}072=3.3\%$, and for
StreamingLLM $(4+4{,}096)/131{,}072=3.1\%$.  Throughput is decoding tokens per second.  The ablations also report perplexity on PG19
\citep{rae2020compressive}, over non-overlapping 128K-token windows, scoring the tokens after the
first 4,096 of each window.

\paragraph{Baselines.}
We compare with full attention, StreamingLLM \citep{xiao2024streamingllm}, H2O
\citep{zhang2023h2o}, SnapKV \citep{li2024snapkv}, KVMerger \citep{wang2024kvmerger}, and DHSA
with its key--value cache offloaded to CPU memory \citep{xionglong}.  The cache policies
keep a comparable GPU share; DHSA keeps a bounded GPU state, but its CPU cache grows with the
stream, while the total state of \method is bounded.

\subsection{Main Results}
\label{sec:main}

Table~\ref{tab:main} gives the results.  Among the methods with bounded state, \method is the
most accurate on all four benchmarks: against SnapKV, the strongest cache policy, it gains 7.5
points on LongMemEval, 4.7 F1 on LoCoMo, 7.4 points on RULER-128K, and 19.3 points on
Update-128K, at a throughput 3\% lower (34.6 against 35.8 tokens per second).  The largest gain is
on updates, where merging hurts most: KVMerger is more accurate than SnapKV on the other three
benchmarks but 7.5 points less accurate on Update-128K, consistent with averaging an
updated fact with its old value, which \method never does.  DHSA with CPU offloading, whose total
state is unbounded, is 2.1 points below \method on LongMemEval and 6.3 points below on Update-128K,
and it decodes at 21.7 tokens per second.  Full attention remains ahead, 5.5 points above
\method on LongMemEval and 7.6 on Update-128K.

\subsection{Retention against the Guarantee}
\label{sec:retention}

\begin{figure}[t]
\centering
\includegraphics[width=\columnwidth]{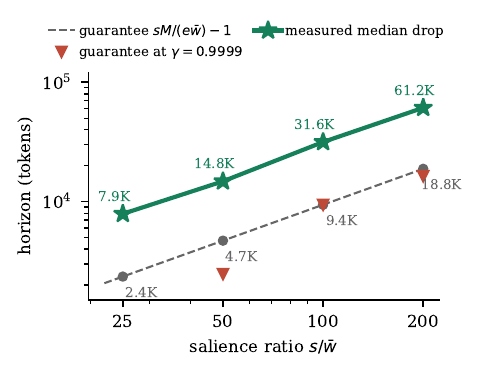}
\caption{Guaranteed retention horizon $L^\star$ of Proposition~\ref{prop:horizon} and the
measured median horizon at which a fact is dropped, on a controlled stream with oracle fact
identities and $M=256$, with the decay rate tuned to each ratio; triangles give the guarantee
at the fixed end-to-end rate $\gamma=0.9999$, which is zero at ratio 25.  Values are in
Table~\ref{tab:retention}.}
\label{fig:retention}
\end{figure}

\begin{table}[t]
\centering
\small
\begin{tabular}{lr}
\toprule
Matcher diagnostic & Value \\
\midrule
Fact-match precision & 96.8\% \\
Fact-match recall & 84.1\% \\
Different-fact collision rate & 3.2\% \\
Same-fact missed-match rate & 15.9\% \\
\bottomrule
\end{tabular}
\caption{The training-free cosine matcher with $\theta=0.92$ against human-labeled fact pairs.}
\label{tab:matcher}
\end{table}

Figure~\ref{fig:retention} tests Proposition~\ref{prop:horizon} on a controlled stream whose fact
identities are known; for each salience ratio, the decay rate is set to the optimum of the
proposition, $\gamma=1-e\bar w/(sM)$, from 0.999575 at ratio 25 to 0.999947 at ratio 200, while the
end-to-end experiments use $\gamma=0.9999$.  At that fixed rate, the guaranteed horizons are smaller:
none at ratio 25, and 2,468, 9,399, and 16,330 tokens at ratios 50, 100, and 200
(Table~\ref{tab:retention}).  For salience ratios from 25 to 200, every fact is held throughout its
guaranteed horizon, from 2,353 to 18,834 tokens, as the proposition requires, and the median fact
is dropped only after 7.9K to 61.2K tokens, 3.1 to 3.4 times the guarantee.  Both grow linearly with
the salience ratio, but the guarantee is conservative, as a worst-case bound over all streams must
be.

The guarantee assumes that fact identity is recovered exactly, and the training-free cosine
matcher used in all end-to-end experiments does not always recover it: against human-labeled fact
pairs, its precision is 96.8\% and its recall 84.1\% (Table~\ref{tab:matcher}).  Matching with
$\theta=0.92$ is precise, so only 3.2\% of matches join different facts, which lets a later
value replace an unrelated one; it misses 15.9\% of same-fact arrivals, which then enter as new
facts and split the weight of their fact across slots.  The 100\% retention of
Figure~\ref{fig:retention} therefore applies to the oracle matcher, or whenever
Assumption~\ref{ass:sep} holds, and not to every fact in the end-to-end results.

\subsection{Updates and Interference}
\label{sec:updates}

\begin{table}[t]
\centering
\small
\setlength{\tabcolsep}{3pt}
\begin{tabular}{lrrr}
\toprule
Method & Delayed ret. & Latest & Stale \\
\midrule
Full attention & 100\% & 87.0 & 1.8\% \\
StreamingLLM & 0\% & 41.0 & 2.1\% \\
H2O & 72.6\% & 57.4 & 24.1\% \\
SnapKV & 75.8\% & 60.1 & 21.7\% \\
KVMerger & 79.4\% & 52.6 & 31.8\% \\
\method & 86.9\% & 79.4 & 5.1\% \\
\bottomrule
\end{tabular}
\caption{Update-128K: share of delayed updated facts still held at the query (delayed ret.),
accuracy of returning the latest value over all examples (latest), and share of answers that
return a superseded value (stale).}
\label{tab:updates}
\end{table}

Table~\ref{tab:updates} breaks down Update-128K.  Its 40\% recent-update controls keep the latest
value in the window, where every method can answer, so accuracy over all examples mixes the two
parts: StreamingLLM scores about 96.8\% on the controls and 3.8\% on delayed queries, which gives
$0.4\cdot96.8+0.6\cdot3.8=41.0$, and its 0\% retention refers to the delayed facts, which it has
evicted.  \method holds 86.9\% of the delayed facts at query time,
more than any cache policy, and returns a superseded value in only 5.1\% of answers.  KVMerger
holds more facts than SnapKV, 79.4\% against 75.8\%, but returns a stale value in 31.8\% of
answers, the highest rate, consistent with merging an update into its old value; H2O and SnapKV,
which can keep old and new tokens side by side, return stale values in 24.1\% and 21.7\% of
answers.
Because a \method slot holds only the latest arrival of its fact (Proposition~\ref{prop:update}),
its stale rate is close to that of full attention, 1.8\%; the remaining stale answers are
consistent with the 15.9\% of same-fact arrivals that the matcher misses, which leave an old
value in a separate slot.

\subsection{Parallel Ingestion}
\label{sec:parallel}

\begin{table}[t]
\centering
\small
\setlength{\tabcolsep}{3pt}
\begin{tabular}{rrrrr}
\toprule
Shards & RULER & Retained & Speedup & Merge \\
\midrule
1 & 78.6 & 86.9\% & 1.00$\times$ & -- \\
2 & 78.0 & 85.9\% & 1.82$\times$ & 0.4\,ms \\
4 & 76.8 & 84.2\% & 3.21$\times$ & 0.9\,ms \\
8 & 74.1 & 81.0\% & 5.05$\times$ & 1.8\,ms \\
\bottomrule
\end{tabular}
\caption{Parallel ingestion: the context is split into shards read on separate A100 GPUs, and
their memories of $M=256$ slots are merged.  Retained is the share of facts held at the query;
speedup is in prefill time over one GPU.}
\label{tab:parallel}
\end{table}

Table~\ref{tab:parallel} splits the 128K-token context into shards, each read on its own GPU from
the same sinks, and merges their memories (Section~\ref{sec:merge}).  Two shards almost halve
prefill time, a 1.82$\times$ speedup, for 0.6 points of RULER-128K and one point of fact retention;
eight shards reach 5.05$\times$ but lose 4.5 RULER points and 5.9 points of retention.  Merging costs
at most 1.8\,ms.  Proposition~\ref{prop:merge} guarantees that the merged memory is as good a summary
of the shards' arrivals as a single memory is, but the arrivals themselves differ: a shard
does not see the content before it, so its hidden states, and hence its keys, values, and
saliences, differ from those of sequential reading.  Parallel ingestion is therefore an
approximation of sequential inference, and the loss grows with the number of shards.

\subsection{Ablations}
\label{sec:ablation}

\begin{table}[t]
\centering
\small
\setlength{\tabcolsep}{2pt}
\begin{tabular}{lrrrrr}
\toprule
Configuration & LME & Update & RULER & PPL & tok/s \\
\midrule
\method & 57.9 & 79.4 & 78.6 & 6.90 & 34.6 \\
No decay & 54.8 & 68.2 & 73.9 & 6.96 & 34.7 \\
No read refresh & 53.6 & 72.1 & 75.4 & 6.94 & 35.1 \\
Uniform weights & 52.4 & 66.8 & 72.7 & 7.01 & 34.8 \\
Token identity only & 53.1 & 61.5 & 70.4 & 6.98 & 34.9 \\
Average repeats & 55.0 & 57.8 & 74.9 & 7.08 & 34.5 \\
No cap, $\omega=1$ & 58.3 & 80.6 & 78.9 & 7.28 & 34.6 \\
\bottomrule
\end{tabular}
\caption{Ablations: LongMemEval (LME), Update-128K, RULER-128K, PG19 perplexity, and decoding
throughput.  Uniform weights give every arrival weight one; token identity only treats every
token as its own fact; average repeats stores the mean of a fact's values instead of the latest.}
\label{tab:ablation}
\end{table}

Table~\ref{tab:ablation} removes one component at a time; throughput stays between 34.5 and
35.1 tokens per second throughout.  Every write component matters.  Without decay, old weight
never fades, as Proposition~\ref{prop:horizon} warns, and Update-128K falls by 11.2 points.  Without
read refresh, facts that are used are not kept, which costs 4.3 points on LongMemEval.  Uniform
arrival weights, which ignore salience, cost 5.5 points on LongMemEval and 12.6 on Update-128K.
Treating every token as its own fact, so that repeated mentions never accumulate weight, costs
17.9 points on Update-128K.  Averaging the values of a fact instead of keeping the latest is the
worst variant on updates, 57.8, 21.6 points below \method, which isolates the cost of averaging.
Removing the cap raises accuracy slightly, by 0.3 to 1.2 points, but raises PG19 perplexity from
6.90 to 7.28, which is the trade-off that Proposition~\ref{prop:stab} bounds.

\section{Related Work}
\label{sec:related}

\paragraph{Streaming and cache policies.}
StreamingLLM keeps attention sinks and a recent window \citep{xiao2024streamingllm},
DuoAttention keeps the full cache only for retrieval heads \citep{xiao2025duoattention},
H2O, SnapKV, and FastGen retain heavy hitters, observation-window selections, or
head-specific patterns \citep{zhang2023h2o,li2024snapkv,ge2024fastgen}, Quest loads
query-relevant pages \citep{tang2024quest}, and DHSA reduces attention cost under memory
constraints \citep{xionglong}.  H2O's heavy hitters are tokens with the largest
accumulated attention in the cache; \method uses the frequent-items problem in its
streaming sense, over facts that arrive repeatedly, with the guarantees of its
deterministic algorithms.

\paragraph{Merging, compaction, and compressive memory.}
D2O and KVMerger merge evicted or similar entries into retained ones
\citep{wan2024d2o,wang2024kvmerger}, attention matching fits compact keys and values to
reference queries \citep{zweiger2026fast}, InfiniPot compresses the cache to fit a device
\citep{kim2024infinipot}, and Infini-attention trains a compressive memory
\citep{munkhdalai2024infini}.  All of these combine several tokens into one entry, which
blends conflicting values; \method keeps real tokens and decides only which ones.

\paragraph{Recurrent and retrieval memory.}
Transformer-XL, the Recurrent Memory Transformer, and Memorizing Transformers carry segment
states, memory tokens, or retrievable key--value pairs
\citep{dai2019transformerxl,bulatov2022rmt,wu2022memorizing}, state-space models carry a
bounded recurrent state \citep{gu2024mamba}, and retrieval augmentation and InfLLM fetch
stored content from an external store \citep{lewis2020rag,xiao2024infllm}.  \method keeps
its memory on the device and needs no training.

\paragraph{Frequent items in data streams.}
The Misra--Gries and Space-Saving algorithms find frequent items with deterministic error
bounds \citep{misra1982finding,metwally2005efficient}, their weighted versions keep the same
guarantees \citep{berinde2010space}, they are mergeable \citep{agarwal2013mergeable}, and
forward decay adds time decay to such summaries \citep{cormode2009forward}.  We use them as
the write rule of an attention memory, where an item is a fact identified by its key and
its weight is the attention it receives.

\section{Conclusion}
\label{sec:conclusion}

Which evicted tokens a constant-memory model should keep has a classical answer: the
heavy hitters among the facts they express.  \method writes evicted tokens into a weighted
Misra--Gries summary under forward decay, holds real key--value pairs with update
semantics, and reads them with a capped share of attention.  The summary's guarantee turns
into a retention horizon in closed form, reads that use a fact extend it, and memories of
separate shards merge with the same guarantee.  At a GPU state of 3.3\% of the full cache, this
closes much of the gap between cache policies and full attention on updated facts, from 60.1 to
79.4 points against 87.0.

\section*{Limitations}

The guarantees are stated for facts as identified by key matching, and they are exact only
when the keys of different facts are separated.  The cosine matcher joins different facts in
3.2\% of matches, so that a later value replaces an unrelated one, and misses 15.9\% of same-fact
arrivals, which splits a fact's weight across slots.  Salience is a proxy for future demand, measured while a token is in
the window, so a fact that receives little attention before eviction has a short guaranteed
horizon even if it is needed later.  The memory keeps one key--value pair per fact, which
loses the context of multi-token facts unless their tokens are matched to the same fact or
held separately.  The cap that bounds the deviation from sink-window streaming also bounds
how strongly a held fact can influence an output.

\bibliography{refs}

\newpage
\appendix

\section{Worked Example}
\label{app:example}

\paragraph{Panel (a).}
The memory has $M=4$ slots with counters $6.0$ for fact $A$, $3.5$ for $B$, $0.8$ for filler
$f_1$, and $0.6$ for filler $f_2$, without decay.  Fact $C$ arrives with weight $2.0$ and
matches no slot.  Then $\delta=\min(2.0,0.6)=0.6$, the counters become $5.4$, $2.9$, $0.2$,
and $0$, $f_2$ leaves, and $C$ enters with $2.0-0.6=1.4$.  The step removes
$(M+1)\delta=3.0$ of weight from the summary: $W-\hat W$ grows by $2.0+10.9-9.9=3.0$.  The
bound of Proposition~\ref{prop:retain} is tight for $f_2$, whose true weight $0.6$ equals
$0+3.0/5$.

\paragraph{Panel (b).}
The horizon $L^\star=sM/(e\bar w)-1$ is 941, 9,417, and 94,176 tokens for $M=256$ and
salience ratios 10, 100, and 1,000; for $M=64$ and $M=1{,}024$ at ratio 100 it is 2,353 and
37,670.  The 128K line is reached at a ratio of about 1,392 for $M=256$ and 348 for
$M=1{,}024$.

\paragraph{Panel (c).}
With $M=256$ and $s/\bar w=100$, the best rate is $\varepsilon=e/(100\cdot256)=1.062\cdot10^{-4}$,
so $\gamma=0.999894$, and the threshold of Proposition~\ref{prop:refresh} is
$\bar w/(\varepsilon M)=36.8\,\bar w=s/e$.  Unread, the fact's decayed weight $100e^{-\varepsilon\ell}$
crosses the threshold at $\ell=1/\varepsilon=9{,}418$.  Read at $\ell_1=6{,}000$ with refresh
weight $r=60\bar w$, its weight rises from $52.9\bar w$ to $112.9\bar w$ and crosses the threshold
at $\ell=6{,}000+\log(112.9/36.8)/\varepsilon=16{,}559$.

\section{Proofs}
\label{app:proofs}

\paragraph{Proposition~\ref{prop:retain}.}
Work with forward-decayed weights $w=\sigma g(\tau)$, for which the summary is an ordinary
weighted Misra--Gries summary; multiplying by $\gamma^t$ at the end gives decayed weights.
Under Assumption~\ref{ass:sep}, every arrival is attributed to its own fact.  A same-fact
arrival or an insertion into a free slot adds its full weight to the counter of its fact.
A full-memory step lowers $M$ counters and the arrival by $\delta$, which removes $(M+1)\delta$
from the sum of counters relative to the total arrival weight, while the counter of any
single fact loses at most $\delta$ in that step.  Summing over steps, the total loss of any
fact's counter is at most the sum $D$ of the $\delta$'s, and $(M+1)D=W-\hat W$.  Counters
never exceed the true weights, because they only add weights of their own fact and only
decrease otherwise.  Hence $\hat f\le f\le\hat f+D=\hat f+(W-\hat W)/(M+1)$.  If
$f>W/(M+1)$, then $\hat f\ge f-W/(M+1)>0$, so the fact is held, and by the same-fact rule
its slot holds its latest arrival.

\paragraph{Proposition~\ref{prop:horizon}.}
An unread fact of age $\ell$ has $f_t=s\gamma^\ell$, and the other arrivals contribute
$W'_t\le\bar w\sum_{\ell\ge0}\gamma^\ell=\bar w/\varepsilon$, so $W_t=f_t+W'_t$.  By
Proposition~\ref{prop:retain}, the fact is held while $f_t>(f_t+W'_t)/(M+1)$, that is, while
$f_t>W'_t/M$, which holds if $s\gamma^\ell>\bar w/(\varepsilon M)$, that is, if
$\ell<\log(s\varepsilon M/\bar w)/\log(1/\gamma)$.  Since $\log(1/\gamma)=-\log(1-\varepsilon)\le
\varepsilon/(1-\varepsilon)$, every $\ell$ below $(1-\varepsilon)\log(s\varepsilon(M+1)/\bar w)/\varepsilon$
qualifies.  With $\varepsilon=e\bar w/(sM)$ the logarithm equals one, which gives
$(1-\varepsilon)/\varepsilon=sM/(e\bar w)-1$.  Without decay, $W_t$ grows without bound for a stream
whose arrivals keep adding weight, while $f_t=s$ stays fixed, so the condition of
Proposition~\ref{prop:retain} eventually fails, and an adversarial stream of distinct new facts can
then displace the fact.

\paragraph{Proposition~\ref{prop:refresh}.}
After the read, the fact's decayed weight is $(s\gamma^{\ell_1}+r)\gamma^{\ell-\ell_1}$ at age $\ell$,
and the other arrivals contribute at most $\bar w/(1-\gamma)$ as before; the condition $f_t>W'_t/M$ of
the previous proof gives the claim.

\paragraph{Proposition~\ref{prop:update}.}
Slots change their key--value pair only by the same-fact rule, which copies the latest arrival,
or by insertion of a new fact, so no slot ever stores an average.  The value $\nu_j$ enters the
output only through $\lambda o_L=\lambda\sum_j\pi_j\nu_j$, and $\lambda$ and $\pi_j$ depend on keys but
not on values, so $\partial o/\partial\nu_j=\lambda\pi_jI$.  An earlier value of the fact was
overwritten and appears nowhere in the state.

\paragraph{Proposition~\ref{prop:stab}.}
By Equation~\ref{eq:read}, $o-o_W=\lambda(o_L-o_W)$ with $\lambda\le\omega$, and both outputs are
convex combinations of values of norm at most $V_{\max}$.

\paragraph{Proposition~\ref{prop:merge}.}
With a common forward-decay reference, the two summaries count weights on the same scale, and
the merge of Misra--Gries summaries, adding counters and subtracting the $(M+1)$-th largest,
preserves the error bound with the sum of the total weights \citep{agarwal2013mergeable}; the
argument of Proposition~\ref{prop:retain} then applies to the union.

\section{Additional Results}
\label{app:results}

Table~\ref{tab:retention} lists the values behind Figure~\ref{fig:retention}.

\begin{table}[t]
\centering
\small
\setlength{\tabcolsep}{2pt}
\begin{tabular}{rrrrrr}
\toprule
$s/\bar w$ & $\gamma$ & Guarantee & Fixed $\gamma$ & Median drop & Within \\
\midrule
25 & 0.999575 & 2,353 & 0 & 7.9K & 100\% \\
50 & 0.999788 & 4,708 & 2,468 & 14.8K & 100\% \\
100 & 0.999894 & 9,417 & 9,399 & 31.6K & 100\% \\
200 & 0.999947 & 18,834 & 16,330 & 61.2K & 100\% \\
\bottomrule
\end{tabular}
\caption{Retention on the controlled stream with oracle fact identities: the decay rate tuned to each
salience ratio, the guaranteed horizon $L^\star$ at that rate, the guarantee of
Proposition~\ref{prop:horizon} at the fixed end-to-end rate $\gamma=0.9999$, the median horizon at which a fact is dropped, and
the share of facts held throughout their guarantee.}
\label{tab:retention}
\end{table}

\section{Implementation}
\label{app:impl}

\paragraph{Counters.}
Counters are stored relative to a global offset, so lowering all of them by $\delta$ is one
subtraction from the offset; a min-heap over the stored values gives $\min_jc_j$ and the slots
that reach zero.  Forward-decay weights $\gamma^{-t}$ are kept in log space and all counters are
renormalized by a common factor when the exponent exceeds a limit, which does not change any
comparison.

\paragraph{Matching and grouped heads.}
The similarity search at eviction is one matrix--vector product with the slot keys, batched
across key--value heads.  Under grouped-query attention, one memory serves all query heads of a
group, and saliences and refreshes are summed over them.

\paragraph{Reads.}
The read uses two online-softmax accumulators, one for sinks and window and one for the memory,
whose normalizers give $\lambda^\star$; the refresh weights $\lambda\pi_j$ are produced by the memory
accumulator at no extra cost.

\end{document}